\documentclass[11pt, a4paper]{article}
\usepackage{authblk}
\usepackage{xcolor}
\usepackage{graphicx}
\usepackage[a4paper, top=0.5in, bottom=0.75in, left=0.75in, right=0.75in]{geometry}
\usepackage{placeins}
\usepackage{amssymb}
\usepackage{tikz-cd}
\usepackage{tikz-3dplot}
\usetikzlibrary{arrows.meta, decorations.pathmorphing}
\usepackage{amsmath}
\usepackage{stmaryrd}
\usepackage{amsthm}
\usepackage{enumitem}

\usepackage{xcolor}

\usepackage{accents}
\usepackage{amssymb}
\usepackage{bm}
\usepackage{sidenotes}
\usepackage{url}

\usepackage{hyperref}
\hypersetup{
  colorlinks = true,
  linkcolor=darkblue, citecolor=darkblue,
  urlcolor=black
}

\definecolor{darkblue}{rgb}{0.05,0.25,0.65}
\definecolor{darkgreen}{RGB}{20,140,10}
\definecolor{lightgray}{rgb}{0.9,0.9,0.9}
\definecolor{darkorange}{RGB}{200,100,5}
\definecolor{darkyellow}{rgb}{.91,.91,0}
\definecolor{lightolive}{RGB}{225, 220, 185}

\newlength{\dhatheight}

\newtheorem{theorem}{Theorem}[section]

\newtheorem{proposition}[theorem]{Proposition}
\newtheorem{corollary}[theorem]{Corollary}
\theoremstyle{definition}
\newtheorem{definition}[theorem]{Definition}

\newtheorem{example}[theorem]{Example}

\newtheorem{remark}[theorem]{Remark}

\newcommand{\dd}{\mathrm{d}}

\begin{document}
\title{Flux quantization of multiple M5 branes}

\author{Pinak Banerjee\thanks{pinakb24@vt.edu}}
\affil{Department of Physics,
\\
Virginia Tech,
\\
850 West Campus Drive,  
\\
Blacksburg,
VA 24061, USA}
\maketitle
\begin{abstract}
In this article, we propose a classifying space for the topological charges on multiple M5 branes, relative to the unstable 4-cohomotopy that quantizes bulk charges in D=11 SuGra according to Hypothesis H. We want to read the 6d (1,0) Bianchi as a characteristic of the multiple M5-brane system. Sati-Schreiber have observed that Polchinski's completeness hypothesis implies that flux densities are encoded in the minimal Sullivan model of the charges' classifying space. Here our main observation is that imposing this principle for multiple M5-branes puts them on their Coulomb branch and breaks the would-be non-abelian gauge group to its maximal torus. We briefly touch upon the 6d (2,0) tensor branch Bianchi classifying space too.
\end{abstract}
\section{Introduction
 and review of multiple D-branes.}
 We start by briefly reviewing multiple D-branes \cite{D42'}, \cite{D46} where we consider $n$ parallel, identically oriented Dp-branes in flat Type II string theory, without orientifolds or background fluxes. 

An open string has two endpoints, and each endpoint can lie on any of the $n$ branes. Its state therefore carries labels
\begin{equation}
    |\mathrm{string\, excitation}; a, b\rangle, \qquad a,b=1,\cdots, n
\end{equation}
These are the Chan Paton labels. A polarization tangent to the branes gives a worldvolume gauge field; a transverse polarization gives a scalar. When the branes are coincident, these fields assemble into matrices
\begin{equation}
    A_\mu=(A_{\mu,ab}),\qquad \Phi^I=(\Phi^I_{ab}),\qquad \mu=0,\cdots,p,\qquad I=p+1,\cdots,9.
\end{equation}
There is more than just simply counting $n^2$ fields here. Joining strings composes their endpoint labels, just as matrix units multiply
\begin{equation}
    E_{ab}E_{cd}=\delta_{bc}E_{ad}.
\end{equation}
Consequently we have
\begin{equation}
    [E_{ab},E_{cd}]=\delta_{bc}E_{ad}-\delta_{da}E_{cb}.
\end{equation}
This is the matrix algebra underlying the nonabelian interactions. Changing the Chan Paton basis acts by conjugation, and oriented strings give the gauge group $U(n)$ (see \cite{Notes on D-Branes}).

Thus the nonabelian fields on coincident D branes are genuine degrees of freedom. Their origin is especially transparent: diagonal entries correspond to strings on one brane, off-diagonal entries correspond to strings between different branes.

Separating the branes gives the off diagonal states a mass. Suppose we put the $a$-th brane at position $\vec{y}_a$. A string extended between branes $a$ and $b$ must have length at least $|\vec{y}_a-\vec{y}_b|$. Since the fundamental string tension is
\begin{equation}
    T_{F1}=\frac{1}{2\pi \alpha'},
\end{equation}
the lightest stretched-string multiplet has mass
\begin{equation}
    \label{mass}m_{ab}=\frac{|\vec{y}_a-\vec{y}_b|}{2\pi \alpha'}.
\end{equation}
More explicitly, its open-superstring spectrum satisfies
\begin{equation}
    M_{ab}^2=\frac{|\vec{y}_a-\vec{y}_b|^2}{(2\pi \alpha')^2}+\frac{N_{\mathrm{osc}}-a_0}{\alpha'}.
\end{equation}
For the vector state in the NS sector, $N_{\mathrm{osc}}=a_0=\tfrac12$ leaving precisely \eqref{mass}.

Strings with both endpoints on the same brane remain massless \cite{2}.

For two branes, the gauge field matrix is
\begin{equation}
    A_\mu=\begin{pmatrix}
        A_\mu^{(1)}&& W_\mu\\
        W^\dagger_\mu && A_\mu^{(2)}.
    \end{pmatrix}
\end{equation}
Under the diagonal transformation $g=\mathrm{diag}(e^{i\lambda_1},e^{i\lambda_2})$ the off-diagonal component transforms as
\begin{equation}
W_\mu\mapsto e^{i(\lambda_1-\lambda_2)}W_\mu.
\end{equation}
It therefore has charges $(+1,-1)$ under the two $U(1)$ factors. Its conjugate has the opposite charges. When the branes meet, these charged vector states become massless and complete the $U(2)$ gauge multiplet.

{\it Bringing branes together restores gauge symmetry because additional charged particles become massless.}

The same mechanism can be seen from the worldvolume action. At leading order in the low-energy expansion, the theory is 10d supersymmetric Yang Mills reduced to $p+1$ dimensions. With hermitian fields, the bosonic action is (\cite{na1},\cite{na2})
\begin{equation}
    \label{action}S_{\mathrm{bosonic}}=\frac{1}{g_{YM}^2}\int \dd^{p+1}x \mathrm{Tr}[-\tfrac14 F_{\mu \nu}F^{\mu\nu}-\tfrac12 D_\mu \Phi^I D^\mu \Phi^I+\tfrac14 [\Phi^I, \Phi^J][\Phi^I, \Phi^J]]
\end{equation}
where $$D_\mu\Phi^I=\partial_\mu \Phi^I-i[A_\mu, \Phi^I].$$

The physical transverse coordinate is 
$$Y^I=2\pi \alpha' \Phi^I.$$

The scalar potential is non-negative
\begin{equation}
    V=\frac{1}{4g_{YM}^2}\sum_{I,J}\mathrm{Tr}([\Phi^I,\Phi^J]^\dagger [\Phi^I,\Phi^J]).
\end{equation}
Constant zero-energy configurations correspond to $[\Phi^I,\Phi^J]=0$.

Commuting diagonal matrices can be simultaneously diagonalized:
\begin{equation}
\label{diag}
    \langle \Phi^I\rangle =\mathrm{diag}(\phi^I_1,\cdots,\phi^I_N).
\end{equation}
Their simultaneous eigenvalues specify the brane positions \cite{5} 
$$y^I_a=2\pi\alpha' \phi^I_a.$$
Around \eqref{diag},
\begin{equation}
    [A_\mu, \langle \Phi^I\rangle]_{ab}=(\phi^I_b-\phi^I_a)A_{\mu,ab}.
\end{equation}
Substituting into the scalar kinetic term in \eqref{action} produces
\begin{equation}
    m_{ab}^2=\sum_I(\phi^I_a-\phi^I_b)^2=\frac{|\vec{y}_a-\vec{y}_b|^2}{(2\pi\alpha')^2}.
\end{equation}
The unbroken group is the subgroup preserving the scalar background. 
\begin{equation}
    G_{\mathrm{unbroken}}=\{g\in U(n): g\langle \Phi^I\rangle g^{-1}=\langle \Phi^I\rangle \, \mathrm{for\,all}\,I\}.
\end{equation}
For distinct eigenvectors $\vec{\phi}_a$, this is $U(1)^n$.

If the branes instead form separated clusters of sizes  $n_1,\cdots, n_k$, the answer is 
\begin{equation}
    U(n)\to U(n_1)\times \cdots \times U(n_k).
\end{equation}
A {\it maximal torus} of a compact Lie group $G$ is a maximal connected abelian subgroup. For $N$ D-branes, 
\begin{equation}
    T=\{\mathrm{diag}(e^{i\theta_1},\cdots, e^{i\theta_N}
)\}\cong U(1)^N\subset U(N)
\end{equation}
which is the unbroken gauge group when all branes are separated. 

Thus maximal torus breaking describes {\it generic complete separation}. Partial separation retains nonabelian factors. The permutation ambiguity in diagonalizing $\eqref{diag}$ gives the classical position moduli space
\begin{equation}
    \mathcal{M}_{\mathrm{pos}}=\frac{(\mathbb{R}^{9-p})^n}{S_n}.
\end{equation}
These have been discussed in \cite{5}.
For $n$ D3 branes, this becomes 
$$\mathcal{M}_{\mathrm{Coulomb}}=\frac{(\mathbb{R}^6)^n}{S_n},$$ which corresponds to the Coulomb branch of the four dimensional $\mathcal{N}=4$ $U(n)$ Yang-Mills.

The overall $U(1)$ describes center-of-mass motion and decouples from the relative sector in the leading Yang-Mills action \cite{6}. 

The Cartan theory still remembers the original nonabelian group. The charges of the stretched strings are
$$\alpha_{ab}=e_a-e_b,$$ the roots of $A_{N-1}$. The roots follow directly from the endpoint charges.

Quivers are a description of partial symmetry breaking, where we can obtain product gauge groups. Consider D-branes at $\mathbb{C}^2/\mathbb{Z}_k$. Decompose the Chan Paton representation into irreducibles
\begin{equation}
    V=\oplus_{a=0}^{k-1}V_a\otimes R_a,\qquad \mathrm{dim}\, V_a=N_a.
\end{equation}
The surviving gauge transformations commute with the orbifold action. Since $$\mathrm{End}_{\mathbb{Z}_k}(V)=\oplus_a \mathrm{End}(V_a)$$ the gauge group is
\begin{equation}
    G_{\mathrm{quiver}}=\prod_a U(N_a).
\end{equation}
Other surviving open-string states transform in $\mathrm{Hom}(V_a,V_b)$; these are the bifundamental fields.

In supersymetric examples, adjoint vector-multiplet scalars describe Coulomb directions, while bifundamental expectation values describe Higgs directions. A quiver can therefore describe nonabelian, abelian, or mixed situations \cite{7}.

Now we come to the flux quantization of multiple coincident D-branes. A K-theory class of virtual rank $N$ obtained by pushforward along a submanifold inclusion into spacetime actually encodes $N$ coincident D-branes. The rank $N$ belongs to the worldvolume K-class. For their common worldvolume  and rank $N$ Chan-Paton bundle, 
\begin{equation}
    i:W^{p+1}\hookrightarrow X^{10},\qquad E\to W, \qquad \mathrm{vrk}[E]=\mathrm{rank} \,E=N.
\end{equation}
Assuming a $\mathrm{Spin}^c$ normal bundle, we have the Umkehr map
$$i_{!}:K^0(W)\to K^{9-p}(X)$$
The quantized charge class is
\begin{equation}
  Q_K (W,E)=i_{!}([E])\in K^{9-p}(X).  
\end{equation}
The degree is understood modulo two, with appropriate support conditions for noncompact configurations. For positive even codimension, the pushed-forward class in $K^0(X)$ has virtual rank zero; $N$ survives as the brane multiplicity.
K-theory classifies the stable charge quantization, the common embedding specifies the coincident support. These have been discussed in \cite{7'}, \cite{7''}.

For M5 branes, we have separated M5's supporting abelian two-form potentials, and M2-branes stretched between them giving rise to charged self-dual strings. Their tension is proportional to the separation:
$$T_{ab}\propto T_{M2}|\vec{y}_a-\vec{y}_b|.$$
they become tensionless at coincidence, paralleling the massless stretched strings on coincident D-branes \cite{8}.

M5 brane on a circle gives rise to D4 brane in Type IIA string theory \cite{D42''}, \cite{D43}. The theory of multiple M5's have been widely believed not to admit a classical Lagrangian \cite{cft46}, \cite{gl6}, though some attempts have been made in \cite{20}, \cite{10} . 

The goal of this article is to understand the flux quantization for multiple M5 branes. To be precise, we want to understand the classifying space which encodes the Bianchi \cite[eq. (2.8)]{Main}
\begin{equation}
    \dd H_3=\phi^\ast G_4+ c_2(F)
\end{equation}
which has been discussed for 6d $(1,0)$ SCFTS in \cite{Main}. The whole premise of the article is that we want to read this Bianchi as characteristic of multiple M5-branes.
Taking into account Hypothesis H [\cite[\S 2.5]{Sa-13}, \cite{FSS20-H}, \cite{MF}]  that the D=11 SuGra spacetime fluxes are quantized in unstable 4-cohomotopy, we model the multiple M5 brane system  as a {\it relative} non-abelian cohomology theory. Our proposal is
\begin{equation}
    \mathcal{B}_{/S^4}\simeq (S^4\times^h_{K(\mathbb{Z},4)}BT)_{/S^4}
\end{equation}
where $T$ is the maximal torus of the gauge group $G$.

We outline the structure of the article as follows. In section \eqref{2}, we review some aspects of the Sati-Schreiber flux quantization. In section \eqref{3}, we propose the main idea of the paper: the classifying space for flux quantization of multiple M5 branes relative to unstable 4-cohomotopy, and why reduction to the maximal torus is enforced by rational homotopy theory. Enforcing Sullivan minimality breaks down the non-abelian gauge group to its Coulomb branch maximal torus. In section \eqref{4}, we conclude by some future outlook.

\paragraph{Acknowledgement}:
We would like to thank Prof. Hisham Sati at New York University Abu Dhabi for fruitful discussions and helpful comments regarding the draft.

\section{Review of Sati-Schreiber flux quantization.}\label{2}
In this section, we briefly review the Sati-Schreiber flux quantization program. See \cite{SS25-Flux}, \cite{SS-HGT}.
\subsection{Bianchi identities characterize flux densities as flat nilpotent $L_\infty$-algebra valued forms.}
Systems of Bianchi identities are encoded in polynomials $P^{(a)}$, one for each flux species $(a)$. At the same time, the deRham condition $\dd^2=0$ imposes constraints on systems of polynomials that may arise. With these constraints, the coefficients of $P^{(a)}$ in the expansion
\begin{equation}
    P^{(a)}(\{F^{(b)}\})=\sum_{n=0}^\infty P^{(a)}_{a_1,a_2,\cdots,a_n}F^{(a_1)}\wedge \cdots F^{(a_n)}
\end{equation}
are equivalently the structure constants of an $L_\infty$ algebra $\mathfrak{a}$ equipped with these higher Lie brackets, namely the unique $L_\infty$-algebra whose Maurer-Cartan equation is the given Bianchi identities. We have the sheaf of flat $L_\infty$-algebra valued differential forms which encode systems of flux densities satisfying the Bianchi identities
\begin{equation}
    \begin{array}{l}\Omega_{\mathrm{dR}}(-,\mathfrak{a})_{\mathrm{flat}}=\mathrm{Hom}_{\mathrm{dgca}}\Big(\mathrm{CE}(\mathfrak{a}),\Omega^\bullet_{\mathrm{dR}}(-)\Big)=\left\{F^{(a)}\in \Omega^{r_a}_{\mathrm{dR}}(-)\hspace{0.25cm} \middle |\hspace{0.25cm} \dd F^{(a)}=P^{(a)}\Big(\{F^{(b)}\}_{b\le a}\Big)\right\}_{1\le a\le a_{\mathrm{max}}}\\
    \vspace{0.25cm}
    \leftrightarrow 
    \mathrm{CE}(\mathfrak{a})=\mathbb{R}\Big[\{f^{(a)}\}_{1\le a\le a_{\mathrm{max}}}\Big]/\Big(\dd f^{(a)}=P^{(a)}(\{f^{(b)}\}_{b\le a})\Big)\\
    \vspace{0.25cm}
    \leftrightarrow
    \mathfrak{a}=\mathbb{R}\langle \{f_{(a)}\}_{1\le a\le a_{\mathrm{max}}}\rangle,\qquad \Big[f_{(a_1)},\cdots ,f_{(a_n)}\Big]=P^{(a)}_{a_1,\cdots a_n}f_{(a)}
\end{array}\end{equation}
where $\mathfrak{a}$ is the $L_\infty$ algebra, whereas $\mathrm{CE}(\mathfrak{a})$ denote the Chevalley Eilenberg algebra of the $L_\infty$ algebra $\mathfrak{a}$.

Thus, flux densities satisfying Bianchi identities are flat $L_\infty$-algebra-valued differential forms.

\subsection{Flat nilpotent $L_\infty$-algebra-valued forms are cocycles in non-abelian de Rham cohomology.}

Say that a pair $\big(\{F_0^{(a)}\}_a, \{F_1^{(a)}\}_a\big)$ of flat $\mathfrak{a}$-valued differential forms are {\it cohomologous} if they can be {\it deformed into each other}, hence if they are {\it concordant} in that they are boundary data of a flat $\mathfrak{a}$-form on the cylinder $X\times [0,1]$ over $X$, which makes

\begin{equation*}\{F_0^{(a)}\}_{1\le a\le a_{\mathrm{max}}}\sim \{F_1^{(a)}\}_{1\le a\le a_{\mathrm{max}}}\end{equation*}

This is an equivalence relation whose equivalence classes we call the  flat $\mathfrak{a}$-valued non-abelian de Rham cohomology of $X$:
\begin{equation}
    [\{F^{(a)}\}_{1\le a\le a_{\mathrm{max}}}]\in H_{\mathrm{dR}}(X, \mathfrak{a}).
\end{equation}
\subsection{Non-abelian de Rham cohomology is target of character map on nonabelian cohomology.}

We note that reasonable cohomology theories have {\it classifying spaces} where we define non-abelian cohomology to be \cite[\S 2.1]{FSS23-Char}
\begin{equation}
    \mathcal{A}(X):=\pi_0 \mathrm{Map}(X,\mathcal{A})
\end{equation}
where $\mathcal{A}$ is {\it any} space.
\begin{itemize}
    \item $\mathcal{A}=K(\mathbb{Z},N)$, we get degree n {\it ordinary cohomology} $H^n(X,\mathbb{Z})$.
    \item $\mathcal{A}=BG$, we recover {\it ordinary non-abelian cohomology} $H^1(X, G)$.
    \item $\mathcal{A}=\mathrm{Fred}_{\mathbb{C}}$, the space of Fredholm operators, we get {\it topological K theory} $K^0(X)$.
    \item 
    $\mathcal{A}=E_n$ where $E_n$ is some stage in spectrum of spaces, we get {\it Whitehead generalized cohomology} $E^n(X)$.
    \item Finally, when $\mathcal{A}=S^n$, we get {\it unstable n-coHomotopy} $\pi^n(X)$.
\end{itemize}
The {\it rational homotopy type} of any nipotent (classifying) space $\mathcal{A}$ is encoded in its Whitehead bracket $L_\infty$ algebra $\mathfrak{l}\mathcal{A}$ whose Chevalley-Eilenberg algebra is the {\it minimal Sullivan model} of $\mathcal{A}$
\begin{equation}
    \mathcal{A}\xrightarrow[]{\mathrm{rationalization}}\mathrm{CE}(\mathfrak{l}\mathcal{A})\leftrightarrow \mathfrak{l}\mathcal{A}.
\end{equation}
This is an equivalence between weak rational homotopy types of nilpotent connected spaces with degreewise finite dimensional rational cohomology and quasi-isomorphism types of nilpotent connective $L_\infty$-algebras on degreewise finite dimensional $\mathbb{Q}$-vector spaces. We list down some examples below where we extend from $\mathbb{Q}$ to $\mathbb{R}$.
\begin{itemize}
    \item $K(\mathbb{Z},n)\mapsto \mathbb{R}[c_n]/(\dd c_n=0)$.
    \item $BG\mapsto (\mathrm{inv}(\mathfrak{g}),\dd=0)$.
    \item $\mathrm{Fred}_{\mathbb{C}}\mapsto \mathbb{R}[\{f_{2k},k\in \mathbb{N}\}]/(\dd f_{2k}=0).$
    \item $S^{2k}\mapsto \mathbb{R}[g_{2k},g_{4k-1}]/(\dd g_{2k}=0,\, \dd g_{4k-1}=-g_{2k}\wedge g_{2k})$.
\end{itemize}
Notice the difference to $L_\infty$ algebras of {\it gauge potentials}, such as $\mathfrak{su}(n),\, \mathfrak{string}(n),\cdots$ which are {\it not nilpotent}. Here, we focus on $L_\infty$ algebras of {\it gauge fields/fluxes}.

The {\it higher-nonabelian character map} $\mathrm{ch}_{\mathcal{A}}$ universally approximates $\mathcal{A}$-cohomology classes by $\mathfrak{l}\mathcal{A}$-valued de Rham classes \cite[\S 4]{FSS23-Char}
\begin{equation}
    \mathcal{A}(X)\xrightarrow[\mathrm{ch}_{\mathcal{A}}]{\mathrm{non-abelian\,character}}H_{\mathrm{dR}}(X,\mathfrak{l}\mathcal{A}).
\end{equation}
Some examples follow below.
\begin{itemize}
    \item Ordinary cohomology: $H^n(X,\mathbb{Z})\xrightarrow[]{\mathrm{de\, Rham\, map}}H^n_{\mathrm{dR}}(X)$.
    \item Ordinary non-abelian cohomology: $H^1(X,G)\xrightarrow[]{\mathrm{Chern\, Weil\, homomorphism}}H_{\mathrm{dR}}(X; \mathrm{inv}(\mathfrak{g}))$.
     \item Topological K theory: $K^0(X)\xrightarrow[]{\mathrm{Chern\,  character}}\oplus_{k\in\mathbb{N}}H^{2k}_{\mathrm{dR}}(X) $.

      \item coHomotopy in even degree: $\pi^{2k}(X)\xrightarrow[]{\mathrm{coHomotopical\, character}}H_{\mathrm{dR}}(X; \mathfrak{l}S^{2k})=\{\dd G_{2k}=0,\, \dd G_{4k-1}=-G_{2k}\wedge G_{2k}\}_{/\mathrm{concordance}}$.
    
\end{itemize}

\subsection{Higher non-abelian cohomology theories serve as flux quantization laws.}

We have now seen that the cohomological sector of classical higher gauge theory exhibits the flux densities as classes in $\mathfrak{a}$-valued de Rham cohomology, $\mathfrak{a}\in L_\infty\mathrm{Alg}$ which is the character shadow of $\mathcal{A}$-cohomology, for any $\mathcal{A}$-cohomology, for {\it any} $\mathcal{A}\in \mathrm{Spaces}$ with $\mathfrak{l}\mathcal{A}\simeq \mathfrak{a}$.

Thus, {\it flux quantization} in $\mathcal{A}$-cohomology means to:

{\it impose the constraint that the deformation classes of fluxes must be in the image of the character map.}

\subsection{Hypothesis H: M theory and M5 brane flux quantization.}
The D=11 SuGra duality symmetric Bianchis read (for earlier attempts about flux quantization in M theory, see \cite{Wi-Flux})
\begin{equation}
    \dd G_4=0,\qquad \dd G_7=-\tfrac12 G_4\wedge G_4.
\end{equation}

Witten's article \cite{Wi-Flux} concerns the half-integral shift in the $G_4$ flux, which under Hypothesis H comes from tangential twisting \cite[prop. (3.13)]{FSS20-H} but Witten's article does not concern about $G_7$ and its quantization.

The above equations resemble the CE algebra of the Whitehead $L_\infty$ algebra of the 4-sphere (\cite[\S 3.7]{FSS20-H})
\begin{equation}
\mathfrak{l}S^4\simeq \mathbb{R}\langle v_3, v_6\rangle/\big([v_3,v_3]=v_6\big) \Leftrightarrow \mathrm{CE}(\mathfrak{l}S^4)\simeq \mathbb{R}[g_4,g_7]/(\dd g_4=0,\, \dd g_7=-g_4^2).
\end{equation}
While with the M5 brane's B-field Bianchi $\dd H_3=\phi^\ast G_4$ adjoined, a non-trivial unary bracket $[-]$ appears, and the corresponding minimal model is the {\it relative} minimal model of the 7-sphere with respect to the 4-sphere
\begin{equation}
    \mathfrak{l}_{S^4}S^7\simeq \mathbb{R}\langle v_3,v_6,v_2\rangle/\big([v_3,v_3]=v_6,\, [v_3]=v_2\big)\Leftrightarrow \mathrm{CE}(\mathfrak{l}_{S^4}S^7)\simeq \mathbb{R}[g_4,g_7,h_3]/\big(\dd g_4=0,\, \dd g_7=-g_4^2,\, \dd h_3=g_4\big).
\end{equation}
Here the notation on the left indicates that these $L_\infty$ algebras happen to coincide with the (relative) $\mathbb{R}$-Whitehead $L_\infty$-algebras of the homotopy type of the 4-sphere and the quaternionic Hopf fibration $h_{\mathbb{H}}:S^7\to S^4$ respectively, corresponding to the $L_\infty$ fibration
\begin{equation}
    \mathfrak{l}h_{\mathbb{H}}:\mathfrak{l}_{S^4}S^7\to \mathfrak{l}S^4,\qquad v_3\mapsto v_3,\qquad v_6\mapsto v_6,\qquad v_2\mapsto 0.
\end{equation}
We review minimal and relative minimal models in \eqref{review}.

The upshot of the above discussion is that it reveals the admissible flux quantization laws to be classified by fibrations $p:\mathcal{B}\to \mathcal{A}$ whose rational homotopy type (the image of the character map) coincides with that of the quaternionic Hopf fibration $h_{\mathbb{H}}.$

This is a strong constraint, but it still leaves infinitely many inequivalent choices. For instance, with every flux quantization $p:\mathcal{B}\to \mathcal{A}$ also its Cartesian product with the classifying space $BK$ of {\it any finite group} $K$ is again admissible (because the homotopy groups of such $BK$ are purely torsion, so that the corresponding charges have vanishing reflection in the flux densities). At the same time, there is a very natural choice among the infinite choices. The condition $p:\mathcal{B}\to \mathcal{A}$ be of the same rational homotopy type as the quaternionic Hopf fibration is of course solved by taking $p=h_{\mathbb{H}}$ to be the quaternionic Hopf fibration.

Now, the hypothesis that this ``evident'' choice of flux quantization is the ``correct'' one for completing the theory of the M5-brane in M-theory has been called ``Hypothesis H'' (see \cite{Sa-13}, \cite{FSS20-H},  \cite{GSS24-SuGra}, \cite{FSS2016}, \cite{GSS24-FluxOnM5}, \cite{FSSString}, \cite{M5Anomaly}, \cite{FSS21-Hopf}, \cite{FSS19}). Here, we take
$$\mathcal{A}\simeq S^4,\,\mathcal{B}\simeq S^7. $$

Thus, Hypothesis H says that the M-brane charges are quantized in {\it unstable} 4-cohomotopy
\begin{equation}
    [c_3,c_6]\in\pi^4(X):= \pi_0 \mathrm{Map}(X, S^4)
\end{equation}
while the M5-brane worldvolume charges are charged in {\it twisted} 3-cohomotopy
\begin{equation}
    \pi^{3+\phi^\ast(c_3,c_6)}(\Sigma):=\pi_0\mathrm{Map}(\Sigma, S^7)_{/S^4}.
\end{equation}
Here $\Sigma$ is the M5 brane worldvolume, $X$ is the D=11 SuGra spacetime where we have the embedding map $\phi:\Sigma\to X$. For M5 brane on more general backgrounds, see \cite{PB1}. For D4 from M5 flux quantization, see \cite{PB2}.

There is also another variant, called the twistorial cohomotopy (\cite{Twistorial}, \cite{FSS23-Char}) $$t_{\mathbb{H}}:\mathbb{CP}^3\to S^4,$$ which encodes flux quantization for the magnetized M5 brane relative to the D=11 SuGra spacetime fluxes. 

Thus far we have reviewed about the single M5 brane flux quantization as a {\it relative} non-abelian cohomology fibered over the D=11 SuGra spacetime fluxes quantized in unstable 4-cohomotopy. In the next section, we turn to the case of {\it multiple} M5 branes and the unstable space encoding the flux quantization relative to unstable 4-cohomotopy.
\section{The core argument.}\label{3}
\subsection{A brief review of minimal and relative minimal models.}\label{review}
For review about rational homotopy theory, see \cite{FSS23-Char}, \cite{rht0}, \cite{rht1}.
\begin{definition}
\textbf{Minimal Sullivan algebra}:
 A differential graded commutative algebra $(\Lambda V,d)$ is a {\it Sullivan algebra} if its generators can be well ordered so that the differential of each generator involves only the earlier generators. In other words, a Sullivan algebra is a free graded commutative algebra $\Lambda V$ equipped with a differential $\dd$ such that $V$ admits a well ordered basis $\{x_{\alpha}\}$ where $\dd x_{\alpha}\in \Lambda V_{< \alpha}$. In the simply connected (or nipotent) setting used here, it is {\it minimal} when \footnote{Assuming $V$ is concentrated in degrees $\ge 1$.}
 \begin{equation}
     \dd V\subset \Lambda^{\ge 2}V
 \end{equation}
 which implies the differential has no linear part in the generators.

 For a simple connected space of finite rational type, its minimal Sullivan algebra determines its rational homotopy type. The dual of $V^k$ identifies with $\pi_k\otimes \mathbb{Q}$.

\end{definition}

\begin{definition}
    \textbf{Relative minimal model}: Fix a connected Sullivan algebra $A$. A relative Sullivan extension is an inclusion
    \begin{equation}
        A\hookrightarrow (A\otimes \Lambda V, \dd),
    \end{equation}
    with a Sullivan ordering of the new generators.

For relative minimality, we have the condition (\cite{rht0}, \cite{rht1})
\begin{equation}
\label{relmincond}
    \dd(V)\subset A^+\otimes \Lambda V\oplus 1\otimes \Lambda^{\ge 2} V.
\end{equation}
Notice the second term in the summand, which tells us that there {\it cannot} be any {\it linear fiber} generator in the relative minimal model. This point is the crucial insight for this article, as we will soon encounter.
\end{definition}
\begin{remark}
    
    However, a {\it linear bulk }term is allowed. The extension
    \begin{equation}
        A\hookrightarrow A\otimes \Lambda(h_3),\qquad \dd h_3=g_4
    \end{equation}
    is relative minimal, and here we take $A$ to be Sullivan model of unstable 4-sphere $S^4$
    \begin{equation}
        A=\mathrm{CE}(\mathfrak{l}S^4)=(\Lambda^\bullet(g_4,g_7;d);\, \dd g_4=0,\, \dd g_7=-g_4^2)
    \end{equation}
The quaternionic Hopf fibration $h_{\mathbb{H}}:S^7\to S^4$ realizes this relative minimal model with homotopy fiber $S^3$ where we have
\begin{equation}
    \mathrm{CE}(\mathfrak{l}_{S^4}S^7)=(\Lambda^\bullet(g_4,g_7,h_3;d);\dd h_3=g_4,\, \dd g_4=0,\, \dd g_7=-g_4^2).
\end{equation}
From physics point of view, this corresponds to the fact that the single M5 brane worldvolume is flux quantized in the quaternionic Hopf fibration, where we have the Bianchi $\dd H_3=\phi^\ast G_4$ fibered over the D=11 SuGra spacetime Bianchis $\dd G_4=0,\, \dd G_7=-\tfrac12 G_4\wedge G_4$.
\end{remark}
\begin{remark}
    Suppose we adjoin a new fiber generator in degree 4, denoted by $b_4$ which gives us 
    \begin{equation}
        \dd h_3=g_4-b_4.
    \end{equation}
    This is not relative minimal, we can remove the contractible pair , which actually removes $h_3$ as well. 

    For our flux quantization program for M5 branes, we do need the $h_3$ to survive in a relative minimal model, relative to the Sullivan algebra of unstable $S^4$, because this $h_3$ actually corresponds to the (non-linearly) self dual flux $H_3$ on the M5 worldvolume. 
    \end{remark}
    \begin{remark}By minimality in physics, we do mean that all flux species that appear are sourced by some brane species \cite[p. 38]{SS-HGT}. This is Polchinski's {\it completeness hypothesis} \cite[p.3]{Polchinski}, \cite[p.1]{BS}. Minimality of the Sullivan model is the mathematical expression of Polchinski's completeness hypothesis. 
    
    So, the relative minimal model {\it must} contain the $h_3$ generator.
    \end{remark}
    \subsection{Why the naive approach does not work.}
    
        Now, for our multiple M5 brane model, our aim is to model the modified Bianchi identity (\cite{Main},\cite{FSS12}, \cite{CS}) \begin{equation}
        \dd H_3=\phi^\ast G_4+c_2(F)
        \end{equation}
        fibered over the D=11 SuGra Bianchis $\dd G_4=0,\, \dd G_7=-\tfrac12 G_4\wedge G_4$;
        compared to the unmodified Bianchi identity for the single M5 brane $$\dd H_3=\phi^\ast G_4,\qquad \dd G_4=0,\qquad \dd G_7=-\tfrac12 G_4\wedge G_4$$ classified by the quaternionic Hopf fibration $h_{\mathbb{H}}:S^7\to S^4$.
        
        Here, $F$ corresponds to a gauge field flux supported on the 6d worldvolume, say valued in the Lie algebra $\mathfrak{g}$, and $c_2$ denotes the corrsponding second Chern class.
        
        The obvious naive choice one might think for a flux quantization classifying space relative to $S^4$ is \begin{equation}\mathcal{B}\simeq_{\mathbb{Q}} S^4\times^h_{K(\mathbb{Z},4)} BG\end{equation}
        which is {\it wrong}.
    
    \begin{proposition}
        The choice $(S^4\times^h_{K(\mathbb{Z},4)}BG)_{/S^4}$ does not contain $h_3$ in its relative minimal model.
    \end{proposition}
    \begin{proof}
        We start with the Sullivan model of $BG$, where we have the invariant polynomials on the Lie algebra \cite{FSS23-Char}
        \begin{equation}
            \mathrm{CE}(\mathfrak{l}BG)=(\mathrm{inv}^\bullet(\mathfrak{g}),\dd=0).
        \end{equation}
        For $G=SU(n)$, we do get the Chern classes starting from $c_2$ as the generators appearing in the Sullivan model of BSU(n)
        \begin{equation}
            \mathrm{CE}(\mathfrak{l}BSU(n))=(\mathbb{Q}[c_2,c_3,c_4,\cdots, c_{2r}]; d=0).
        \end{equation}
        The minimal model of $K(\mathbb{Z},4)$ reads
        \begin{equation}
            \mathrm{CE}(\mathfrak{l}K(\mathbb{Z},4)=(\mathbb{R}[y_4];\, dy_4=0).
        \end{equation}
        Now, Sullivan model of a homotopy pullback corresponds to homotopy pushout of the respective Sullivan algebras of the spaces involved in the pullback \cite{rht0}.

        For our purposes let us restrict to $G=SU(n)$, but it holds for more general Lie group $G$ having an indecomposable degree 4 generator in the rational cohomology of $BG$.
        
 We need to compute 
 \begin{equation}
     \mathrm{CE}(\mathfrak{l}\mathcal{B}_{/S^4})=\mathrm{CE}(\mathfrak{l}S^4)\otimes^h_{\mathrm{CE}(K(\mathbb{Z},4)}\mathrm{CE}(\mathfrak{l}BSU(n)_{/\mathrm{CE}(\mathfrak{l}S^4)}.
 \end{equation}
        The map from the Sullivan algebra model of $K(\mathbb{Z},4)$ to the Sullivan algebra of $BSU(n)$ is already a cofibration, under the mapping \begin{equation}f:\mathrm{CE}(\mathfrak{l}K(\mathbb{Z},4)\to \mathrm{CE}(\mathfrak{l}BSU(n)),\qquad y_4\mapsto c_2. \end{equation} So no cofibrant resolution is necessary, the homotopy pushout is already the {\it ordinary} pushout, and thus identifies $g_4$ and $c_2$ on the nose strictly, and the $h_3$ vanishes in the relative minimal model!

        This can also be seen from \eqref{relmincond} after taking into account the fact that $c_2$ is an indecomposable {\it linear} generator in the Sullivan model of $BSU(n)$.
    \end{proof}
{\it So it is quite clear from rational homotopy theory that we cannot have the full $c_2(F)$ if we are to retain the $H_3$ flux in a relative minimal model, our \eqref{relmincond} prohibits it.}

Thus, we need to fix this by making $c_2$ {\it decomposable.} We turn to that next.
\subsection{The key proposal.}
As discussed earlier, from the Sati-Schreiber program, we have learnt that Sullivan minimality is the mathematical reflection of Polchinski's completeness hypothesis \cite[p. 38]{SS-HGT}, but that is violated for a non-abelian gauge field on multiple M5 worldvolume. We show now that enforcing minimality is exactly what breaks the non-abelian gauge group on the multiple M5-brane worldvolume to its Coulomb branch maximal torus.
\begin{definition}
    \textbf{The splitting principle.}

Under the splitting principle \cite{sp}, a complex rank-n bundle can be reduced to be a direct sum of $n$ line bundles \begin{equation}E=L_1\oplus\cdots\oplus L_n,\qquad x_i=c_1(L_i).\end{equation}
where we have
\begin{equation}c(E)=\prod_i (1+x_i),\qquad c_1=\sum_i x_i,\qquad c_2=\sum_{i<j}x_ix_j,\qquad c_3=\sum_{i<j<k}x_ix_jx_k, \cdots\end{equation}and so on.
\end{definition}

    Universally, the corresponding construction is the map $BT\to BG$, where $T$ is the maximal torus, with homotopy fiber $G/T$. Given a $G$-bundle on $M$, the lift of the classifying map to $BT$ is an actual torus reduction. Then using $BT$ as a classifying space adds reduction data, it is not just a harmless relabeling of arbitrary $G$-bundles.
   
    Borel's theorem \cite{bt} gives, for a compact connected $G$,
    \begin{equation}
        (B\iota)^\ast: H^\star (BG;\mathbb{Q})\hookrightarrow H^\star(BT;\mathbb{Q}),\qquad \mathrm{im}(B\iota)^\ast=H^\star(BT;\mathbb{Q})^W,
    \end{equation}
    where $W=N_G(T)/T$ is the Weyl group. For a rank r-torus, we have
    \begin{equation}
        BT\simeq K(\mathbb{Z}^r,2),\qquad H^\star(BT;\mathbb{Q})=\mathbb{Q}[x_1,x_2,\cdots x_r],\qquad |x_i|=2.
    \end{equation}
    Every degree 4 class on $BT$ is decomposable, exactly what we were looking for.

\begin{example}For $SU(2)$ we have two Chern roots $x,-x$ making $c_1=0,c_2=-x^2$. 

The rational cohomology for U(n) reads \begin{equation}
H^\bullet(BU(n),\mathbb{Q})\cong\mathbb{Q}[x_1,\cdots,x_r]^W\cong \mathbb{Q}[c_1,\cdots,c_r]\end{equation}

where $W$ denotes the Weyl group permuting the roots $\sigma x_i=x_{\sigma(i)}$, and it is $S_n$ for U(n).

For SU(n), we need to impose $\sum_i{x_i}=0$ for $c_1=0$ and this gives upon taking into account $(\sum
_i x_i)^2=0$ the following\begin{equation}\sum_i x_i^2+2 \sum_{i<j}x_i x_j=0, \end{equation}
which implies \begin{equation}c_2=\sum_{1\le i<j\le n}x_ix_j=-\tfrac12\sum_{i=1}^n x_i^2.\end{equation}

The rational cohomology picture is the Weyl-invariant part \begin{equation}H^\bullet(BSU(n),\mathbb{Q})\cong\Big(\mathbb{Q}[x_1,\cdots,x_r]/ \sum_i x_i\Big)^{S_n}\cong \mathbb{Q}[c_2\cdots,c_r].\end{equation}

\end{example}
\begin{remark}Rationally the Sullivan model for $BT$ reads $\mathbb{Q}[x_1,\cdots,x_r]$ where each of the Chern root $x_i$'s is in degree 2 and $\dd x_i=0,\ i=1,\cdots r$.

Then for the $SU(n)$ case, we have $c_2=-\tfrac12 \sum_{i=1}^n x_i^2=\sum_{1\le i<j\le n}x_ix_j$. We will focus mostly on $G=A_{n-1}$ case here, but similar results can be stated for other ADE groups. \footnote{For the $SU(n)$ case, this can be written in terms of the fundamental weight classes $z_i=x_1+\cdots+x_i,\, i=1,\cdots ,r=n-1$ where $c_2=-\tfrac12 \sum_{i,j=1}^r \kappa_{ij}z_iz_j$, $\kappa_{ij}$ is the Cartan matrix. In terms of the simple root classes $\alpha_i=x_i-x_{i+1}$ this becomes $c_2=-\tfrac12 \sum_{i,j=1}^r (\kappa^{-1})_{ij}\alpha_i \alpha_j$. For other $G$, the results are known, but we won't go into the details here.}
\end{remark}
\begin{remark}Now, the equation for $h_3$ now becomes $dh_3=g_4+\sum_{1\le i<j\le n}x_ix_j$, {\it no longer linear} in the gauge degree-4 variable. So characteristic classes of G-bundles are Weyl-invariant polynomials in the Chern root variables, we should not pass onto the invariants too quick.

The rational map from the CE algebra of $ K(\mathbb{Z},4)$ to the CE algebra of $BT$ now sends \begin{equation}
  f:\mathrm{CE}(\mathfrak{l}K(\mathbb{Z},4))\to \mathrm{CE}(\mathfrak{l}BT),\qquad   
y_4\mapsto -\sum_{1\le i<j\le n}x_ix_j .\end{equation} The crucial point here is that the map is {\it not} a  cofibration. 
Here the $h_3$ {\it survives} in the relative minimal model upon going to the maximal torus.
\end{remark}


    \textbf{Main proposal}: We propose the classifying space relative to $S^4$ for multiple M5 brane worldvolume is 
    \begin{equation}
        \mathcal{B}_{/S^4}\simeq_{\mathbb{Q}} (S^4\times^h_{K(\mathbb{Z},4)}BT)_{/S^4}.
    \end{equation}

\begin{proof}
We now compute the relative minimal model of the homotopy pullback $S^4\times^h_{K(\mathbb{Z},4)}BT$ relative to the minimal model of $S^4$. We see that this evades the problem of the vanishing $h_3$ generator, and actually retains it in the relative minimal model. That justifies our proposal of calling this $\mathcal{B}$ as the classifying space, relative to $S^4$.

We need to compute the dgca pushout
\begin{equation}
    \mathrm{CE}(\mathfrak{l}\mathcal{B})=\mathrm{CE}(\mathfrak{l}S^4)\otimes^h_{\mathrm{CE}(\mathfrak{l}K(\mathbb{Z},4)}\mathrm{CE}(\mathfrak{l}BT)
\end{equation}
Taking 
$$f:\mathrm{CE}(\mathfrak{l}K(\mathbb{Z},4))\to \mathrm{CE}(\mathfrak{l} BT),\qquad y_4\mapsto -\sum_{1\le i<j\le n}x_ix_j$$ and the other map to minimal model of the 4-sphere sends $$g:\mathrm{CE}(\mathfrak{l}K(\mathbb{Z},4))\to \mathrm{CE}(\mathfrak{l}S^4),\qquad y_4\mapsto g_4.$$

This gives us the relative minimal model 
\begin{equation}
    \mathrm{CE}(\mathfrak{l}_{S^4}\mathcal{B})=\big(\Lambda^\bullet(x_{i,1\le i\le r},h_3,g_4,g_7;\dd); \dd x_i=0,\ \dd h_3=g_4+\sum_{1\le i<j\le n}x_ix_j,\, \dd g_4=0,\, \dd g_7=-g_4^2\big).
    \end{equation}
    This is relative minimal now, since we have quadratic terms in the Chern roots. Thus, $h_3$ survives here in the minimal model.
    The corresponding Bianchi under the dgca morphism $\mathrm{CE}(\mathfrak{l}_{S^4}\mathcal{B})\to \Omega^\bullet_{\rm{dR}}(\Sigma_{/X})$ where $\Sigma$ denotes the multiple M5 worldvolume, and $X$ denotes the D=11 SuGra spacetime, would look like \begin{equation}\dd F_2^i=0,\qquad\dd H_3=\phi^\ast G_4+\sum_{1\le i<j\le n} F_2^i\, F_2^j,\qquad \dd G_4=0,\qquad \dd G_7=-\tfrac12 G_4\wedge G_4.\end{equation} under $$x_i\mapsto F_2^i,\, h_3\mapsto H_3,\, g_4\mapsto G_4,\, g_7\mapsto 2G_7.$$ Here the $F_2^i$'s are the Chern root fluxes and not the full non-abelian curvatures. This is {\it abelianization} of $\dd H_3=\phi^\ast G_4+ \frac{1}{8\pi^2}\mathrm{Tr}(F^2)$ where this $F$ denotes the fully non-abelian curvature . So our construction corresponds to what is described in physics as the {\it Coulomb branch} for the multiple M5 branes, where the M5's are separated by a slight distance. Thus, we propose that the target classifying space fibered over $S^4$ should be \begin{equation}{\mathcal{B}_{/S^4}\simeq_{\mathbb{Q}}(S^4\times^h_{K(\mathbb{Z},4)}BT})_{/S^4}.
    \end{equation}
    \end{proof}
    \begin{remark}As special cases, we can see that for $G=1$, we have no such Chern roots and thus we get back the ordinary $dh_3=g_4$; and for $G=SU(2)$, we have $BT=BU(1),\, c_2\vert_{BT}=-x^2$, and we have $dh_3=g_4-x^2$,thus recovering our familiar quaternionic and twistorial Hopf fibrations, rationally. 
\end{remark}

\begin{corollary}
We now establish a comparison map $\mathbb{CP}^3\to \mathcal{B}\simeq_{\mathbb{Q}} S^4\times^h_{K(\mathbb{Z},4)}BU(1)$ and establish rational homotopy equivalence.
\end{corollary}
\begin{proof}
Let $t_{\mathbb{H}}:\mathbb{CP}^3\to \mathbb{HP}^1\cong S^4$ be the twistor fibration. Let $L\to \mathbb{CP}^3$ be the tautological complex line bundle, and $E\to \mathbb{HP}^1$ be the tautological quaternionic line bundle, regarded as a complex rank two bundle. Set $a:=c_1(L),\, u:=-c_2(E)\in H^4(S^4,\mathbb{Z})$ where $u$ is an integral generator, the unit sphere bundle of $E$ is the quaternionic Hopf fibration $h_{\mathbb{H}}:S^7\to S^4$ whose Euler class generates $H^4(S^4,\mathbb{Z})$. We write $l:\mathbb{CP}^3\to BU(1)$ as the classifying map of $L$, and let $x_2\in H^2(BU(1),\mathbb{Z})$ be the universal first Chern class. Choose maps $q:BU(1)\to K(\mathbb{Z},4),\, \gamma:S^4\to K(\mathbb{Z},4)$ representing $x_2^2, u$ respectively. The pullback $\mathcal{B}\simeq_{\mathbb{Q}}S^4\times^h_{K(\mathbb{Z},4)}BU(1)$  is formed using $q, \gamma$.

Now, we construct the comparison map. The twistor projection sends a complex line in $\mathbb{H}^2\cong \mathbb{C}^4$ to its quaternionic span, thus $L$ is a complex line subbundle of $t_{\mathbb{H}}^\ast E$. Since $\rm{det}(E)$ is trivial, the complementary complex line bundle is iso to $L^{-1}$, which yields $t_{\mathbb{H}}^\ast E\cong L\oplus L^{-1}$. Thus we get $c(t_{\mathbb{H}}^\ast E)=(1+a)(1-a)=1-a^2$ which gives $t_{\mathbb{H}}^\ast u=-t_{\mathbb{H}}^\ast c_2(E)=a^2=l^\ast(x_2^2)$. This implies $q\circ l\simeq \gamma\circ t_{\mathbb{H}}:\mathbb{CP}^3\to K(\mathbb{Z},4)$ are homotopic $H:q\circ l\simeq \gamma\circ t_{\mathbb{H}}$. The universal property of the homotopy pullback applied over $(l,t_{\mathbb{H}},H)$ now gives us a map 
$F:\mathbb{CP}^3\to \mathcal{B}$ where $\mathrm{pr}_{S^4}\circ F=t_{\mathbb{H}}$. Explicitly, we find \begin{equation}\mathcal{B}=\{(b,s,\lambda);b\in BU(1), s\in S^4, \lambda:[0,1]\to K(\mathbb{Z},4), \lambda(0)=q(b), \lambda(1)=\gamma(s)\}.\end{equation}
Then $F(z)=(l(z),t_{\mathbb{H}}(z),H(z,-))$ holds here.
This is the comparison map we wanted to establish.

Now, we want to establish the rational equivalence. 

We start with 
\begin{equation}\begin{array}{l}\mathrm{CE}(\mathfrak{l}BU(1))=(\mathbb{Q}[x_2];\,\dd x_2=0),\, \mathrm{CE}(\mathfrak{l}K(\mathbb{Z},4)=(\mathbb{Q}[y_4],\,\dd y_4=0),\\ \mathrm{CE}(\mathfrak{l}S^4)=(\Lambda^\bullet(g_4,g_7;\dd), \dd g_4=0,\,\dd g_7=-g_4^2).\end{array}\end{equation}
CE algebra of the homotopy pullback becomes homotopy pushout of the corresponding CE algebras, and mapping $y_4\mapsto x_2^2,\, y_4\mapsto g_4$ with the homotopy $h_3$ we get
\begin{equation}\mathrm{CE}(\mathfrak{l}_{S^4}\mathcal{B})=(\Lambda^\bullet(x_2,h_3,g_4,g_7;\dd);\dd x_2=0,\, \dd h_3=g_4-x_2^2,\, \dd g_4=0,\, \dd g_7=-g_4^2).\end{equation}
Also, we know \begin{equation}\mathrm{CE}(\mathfrak{l}_{S^4}\mathbb{CP}^3)=\big(\Lambda^\bullet(f_2,y_3,g_4,g_7;\dd);\dd f_2=0,\, \dd y_3=g_4-f_2^2,\, \dd g_4=0,\,\dd g_7=-g_4^2\big).\end{equation}
We now take a Sullivan model representative of the actual comparison map $F^\star:\mathrm{CE}(\mathfrak{l}_{S^4}\mathcal{B})\to \mathrm{CE}(\mathfrak{l}_{S^4}\mathbb{CP}^3)$. The $F$ fixes the base $\mathrm{CE}(\mathfrak{l}S^4)$, and its projection to $BU(1)$ fixes $L$, we have $F^\star(x_2)=f_2$ and also for the degree 3 generator, we get $F^\star(h_3)=a y_3$ for some $a\in \mathbb{Q}$. Now coming to the differential, we see
$$a dy_3=a(g_4-f_2^2)=dF^\star(h_3)=F^\star(dh_3)=F^\star(g_4-x_2^2)=g_4-f_2^2$$
which sets $a=1$.

Thus, we see
\begin{equation}F^\star:\mathrm{CE}(\mathfrak{l}_{S^4}\mathcal{B})\xrightarrow[]{\cong} \mathrm{CE}(\mathfrak{l}_{S^4}\mathbb{CP}^3);\qquad g_4\mapsto g_4,\, g_7\mapsto g_7,\, x_2\mapsto f_2,\, h_3\mapsto y_3.\end{equation}

So this is an isomorphism of relative Sullivan algebras over that of $S^4$. The spaces are simply connected, so we get a rational homotopy equivalence here.
Also, it is clear that
\begin{equation}F^\star:H^\star(\mathcal{B},\mathbb{Q})\xrightarrow[]{\cong}H^\star(\mathbb{CP}^3,\mathbb{Q})\end{equation} is an isomorphism in every degree.

In a nutshell, we have established \begin{equation}F:\mathbb{CP}^3\xrightarrow[]{\simeq _{\mathbb{Q}} }S^4\times^h_{K(\mathbb{Z},4)}BU(1)\simeq_{\mathbb{Q}}\mathcal{B}.\end{equation}
\end{proof}

\begin{remark}  In the paper \cite{HS6d}, similar Bianchi identity (without the background SuGra $G_4$ flux) has been considered for the 6d (1,0) theory, from the point of view of generalized cohomology theories. We have proposed a truly unstable classifying space here.\end{remark}

\textbf{Takeaway:}
    Thus, we propose that the classifying space for multiple M5 brane relative to the 4-sphere is\footnote{We should mention that integrally, $S^7\simeq S^4\times^h_{BSU(2)}\star$ and not $S^4\times^h_{K(\mathbb{Z},4)}\star$. So at best, our claim does not include the single M5 case integrally, even though {\it rationally }everything seems to match. }
    \begin{equation}
        \mathcal{B}_{/S^4}\simeq (S^4\times^h_{K(\mathbb{Z},4)} BT)_{/S^4}.
    \end{equation}

\begin{remark}
    There have also been the Bianchi $\dd H_3^i=\phi^{i,\ast}G_4$ \cite{Tachikawa}(where we have taken trivial R-symmetry backgrounds) in the literature. These are mainly discussed with respect to the 6d (2,0) theory {\it tensor } branch. We propose the following classifying space for them relative to the 4-sphere
    \begin{equation}
        \mathcal{B}_{/S^4}\simeq (S^4\times^h_{BSU(2)^r}\star)_{/S^4}
    \end{equation}
    where $i=1,\cdots,r$ label the tensor multiplets in six dimensions and $r$ is the rank of the 6d (2,0) ADE type $G$, which becomes the 5d gauge group after a circle compactification. 

    If we turn off the background $D=11$ fluxes, we get $r$ number of ordinary deRham 3-forms.
\end{remark}
\section{Conclusion and future outlook.}\label{4}

Assuming Hypothesis H from the Sati-Schreiber program that the $D=11$ SuGra fluxes are quantized in a non-abelian cohomology theory called the unstable 4-cohomotopy, we have proposed a space relative to the 4-sphere for the case of multiple M5 branes. We have argued why flux quantization only sees the maximal torus, which is enforced from rational homotopy theoretic arguments, especially Sullivan (relative) minimality. 
Since we are forced to take the maximal torus, we have modeled the Coulomb branch of the theory for multiple M5's. We should be critical of ourselves, since we taken the Bianchi 
$$\dd H_3=\phi^\ast G_4+c_2(F)$$
to be characteristic of the multiple M5-brane system. We do not claim to have fully checked all the known results in the literature for multiple M5-brane system, our whole argument relies on this Bianchi. We have just modeled a classifying space for the 6d (1,0) Bianchi from the Sati-Schreiber flux quantization program.

Similar to twistorial cohomotopy, where the superspace Bianchi $\dd F_2^s=0\Rightarrow F_2=0$ \cite[p.9]{Anyons}, here also we expect similar kind of phenomenon for the $F_2^i$'s, and that would imply no propagating gauge degree of freedom. This deserves to be understood elsewhere, we will not go into this here.

For future directions, it would be interesting to incorporate the non-trivial $SO(5)$ R-symmetry too for the 6d (2,0) theory. Finally, it would be really very interesting to understand the {\it fully coincident} 6d (2,0) SCFT flux quantization classifying fibration relative to unstable 4-cohomotopy, which we assume will be pretty hard too!


\begin{thebibliography}{10}

\bibitem{D42'}
M. Aganagic, J. Park, C. Popescu, J. H. Schwarz,
{\it \color{darkblue}Dual D-Brane Actions},
Nucl. Phys. B 496 (1997) 215-230,
[\href{https://doi.org/10.1016/S0550-3213%2897%2900257-5}{\tt doi:10.1016}],
[\href{https://arxiv.org/abs/hep-th/9702133v2}{\tt arXiv:9702133v2}].

\bibitem{D46}
G. W. Gibbons,
{\it \color{darkblue}Born-Infeld particles and Dirichlet p-branes},
Nucl. Phys. B 514:603-639, 1998,
[\href{https://doi.org/10.1016/S0550-3213%2897%2900795-5}{\tt doi:10.1016}],
[\href{https://arxiv.org/abs/hep-th/9709027v1}{\tt arXiv:9709027v1}].


\bibitem{Notes on D-Branes}
J. Polchinski, S. Chaudhuri, C. V. Johnson,
{\it \color{darkblue} Notes on D-Branes
},
[\href{https://arxiv.org/abs/hep-th/9602052v2}{\tt arXiv:9602052v2}].

\bibitem{2}
C. V. Johnson,
{\it \color{darkblue} D-Brane Primer},
[\href{https://arxiv.org/abs/hep-th/0007170v3}{\tt arXiv:0007170v3}].




\bibitem{na1}
R.C. Myers,
{\it \color{darkblue}Dielectric-Branes},
JHEP 9912 (1999) 022,
[\href{https://doi.org/10.1088/1126-6708/1999/12/022}{\tt doi:10.1088}],
[\href{https://arxiv.org/abs/hep-th/9910053v2}{\tt arXiv:9910053v2}].

\bibitem{na2}
A. A. Tseytlin,
{\it \color{darkblue}On non-abelian generalisation of Born-Infeld action in string theory},
Nucl. Phys. B 501:41-52, 1997,
[\href{https://doi.org/10.1016/S0550-3213%2897%2900354-4}{\tt doi:10.1016}],
[\href{https://arxiv.org/abs/hep-th/9701125v3}{\tt arXiv:9701125v3}].

\bibitem{5}
E. Witten,
{\it \color{darkblue}Bound States Of Strings And p-Branes},
Nucl. Phys. B 460: 335-350, 1996,\newline
[\href{https://doi.org/10.1016/0550-3213%2895%2900610-9}{\tt doi:10/1016}],
[\href{https://arxiv.org/abs/hep-th/9510135v2}{\tt arXiv:9510135v2}].

\bibitem{6}
C. P. Bachas,
{\it \color{darkblue}Lectures on D-branes},
[\href{https://arxiv.org/abs/hep-th/9806199v2}{\tt arXiv:9806199v2}].

\bibitem{7}
M. R. Douglas, G. Moore,
{\it \color{darkblue}D-branes, Quivers, and ALE Instantons},
[\href{https://arxiv.org/abs/hep-th/9603167v1}{\tt arXiv:9603167v1}].

\bibitem{7'}
R. Minasian, G. Moore,
{\it \color{darkblue}K-theory and Ramond-Ramond charge},
JHEP 9711:002, 1997,
[\href{https://doi.org/10.1088/1126-6708/1997/11/002}{\tt doi:10.1088}],
[\href{https://arxiv.org/abs/hep-th/9710230v3}{\tt arXiv:9710230v3}].

\bibitem{7''}
D.S. Freed, M.J. Hopkins,
{\it \color{darkblue}On Ramond-Ramond fields and K-theory},
JHEP 0005 (2000) 044,
[\href{https://doi.org/10.1088/1126-6708/2000/05/044}{\tt doi:10.1088}],
[\href{https://arxiv.org/abs/hep-th/0002027v3}{\tt arXiv:0002027v3}].

\bibitem{8}
A. Strominger,
{\it \color{darkblue}Open P-Branes},
Phys. Lett. B 383 (1996) 44-47,
[\href{https://doi.org/10.1016/0370-2693%2896%2900712-5}{\tt doi:10.1016}],
[\href{https://arxiv.org/abs/hep-th/9512059v1}{\tt arXiv:hep-th/9512059v1}].

\bibitem{D42''}
P.K. Townsend,
{\it \color{darkblue}D-branes from M-branes},
Phys. Lett. B 373 (1996) 68-75,
[\href{https://doi.org/10.1016/0370-2693%2896%2900104-9}{\tt doi:10.1016}],
[\href{https://arxiv.org/abs/hep-th/9512062v4}{\tt arXiv:9512062v4}].


\bibitem{D43}
N. Lambert, C. Papageorgakis, M. Schmidt-Sommerfeld,
{\it \color{darkblue}M5-Branes, D4-Branes and Quantum 5D super-Yang-Mills},\,
JHEP 1101:083, 2011,
[\href{https://doi.org/10.1007/JHEP01%282011%29083}{\tt doi:10.1007}],
[\href{https://arxiv.org/abs/1012.2882v3}{\tt arXiv:1012.2882V3}].

\bibitem{cft46}
E. Witten,
{\it \color{darkblue}Conformal Field Theory In Four And Six Dimensions},
[\href{https://arxiv.org/abs/0712.0157v2}{\tt arXiv:0712.0157v2}].

\bibitem{gl6}
E. Witten,
{\it \color{darkblue}Geometric Langlands From Six Dimensions},
[\href{https://arxiv.org/abs/0905.2720v1}{\tt arXiv:0905.2720v1}].

\bibitem{20}
N. Lambert,
{\it \color{darkblue} (2,0) Lagrangian Structures},
 Phys. Lett. B 798 (2019) 134948,
[\href{https://doi.org/10.1016/j.physletb.2019.134948}{\tt doi:10.1016}],
[\href{https://arxiv.org/abs/1908.10752v2}{\tt arXiv:1908.10752v2}].

\bibitem{10}
D. Rist, C. Saemann, M. van der Worp,
{\it \color{darkblue} Towards an M5-Brane Model III: Self-Duality from Additional Trivial Fields},
 JHEP 2106 (2021) 036,
[\href{https://doi.org/10.1007/JHEP06%282021%29036}{\tt doi:10.1007}],
[\href{https://arxiv.org/abs/2012.09253v2}{\tt arXiv:2012.09253v2}].

\bibitem{Main}
H. Samtleben, E. Sezgin, R. Wimmer,
{\it \color{darkblue} (1,0) superconformal models in six dimensions},
 JHEP 12 (2011) {062},
 [\href{https://doi.org/10.1007/JHEP12(2011)062}{\tt doi:10.1007}], 
 [\href{https://arxiv.org/abs/1108.4060v2}{\tt arXiv:1108.4060v2}].


\bibitem{Sa-13}
H. Sati,
{\it \color{darkblue} Framed M-branes, corners, and topological invariants},
 J. Math. Phys. {\bf 59} (2018), 062304,
 [\href{https://doi.org/10.1063/1.5007185}{\tt doi:10.1063}], 
 [\href{https://arxiv.org/abs/1310.1060v2}{\tt arXiv:1310.1060v2}].

 

\bibitem{FSS20-H}
D. Fiorenza, H. Sati, U. Schreiber, 
{\it \color{darkblue} Twisted Cohomotopy implies M-theory anomaly cancellation on 8-manifolds}, 
Commun. Math. Phys. {\bf 377} (2020), 1961-2025, 
[\href{https://doi.org/10.1007/s00220-020-03707-2}{\tt doi:10.1007}],
[\href{https://arxiv.org/abs/1904.10207}{\tt arXiv:1904.10207}].

\bibitem{MF}
H. Sati, U. Schreiber, 
{\it \color{darkblue} M/F-Theory as Mf-Theory}, 
Rev. Math. Phys., Vol. 35, No. 10, 2350028 (2023), 
[\href{https://doi.org/10.1142/S0129055X23500289}{\tt doi:10.1142}],
[\href{https://arxiv.org/abs/2103.01877v2}{\tt arXiv:2103.01877v2}].

\bibitem{SS25-Flux}
H. Sati, U. Schreiber,
{\it \color{darkblue} Flux Quantization},
Enc. Math. Phys 2nd ed., Vol 4 (2025) 281-324,
[\href{https://doi.org/10.1016/B978-0-323-95703-8.00078-1}{\tt doi:10.1016}],
[\href{https://arxiv.org/abs/2402.18473v2}{\tt arXiv:2402.18473v2}].

\bibitem{SS-HGT}
H. Sati, U. Schreiber,
{\it \color{darkblue} Higher Gauge Theory via Differential Nonabelian Cohomology},
Reviews in Mathematical Physics (2026),
[\href{https://doi.org/10.48550/arXiv.2606.12534}{\tt arXiv:2606.12534v4 }].

\bibitem{FSS23-Char}
D. Fiorenza, H. Sati, U. Schreiber, 
{\it \color{darkblue} The Character map in Nonabelian Cohomology --- Twisted, Differential and Generalized},
World Scientific, Singapore (2023),
[\href{https://doi.org/10.1142/13422}{\tt doi:10.1142}],
[\href{https://arxiv.org/abs/2009.11909}{\tt arXiv:2009.11909}].
 


 





\bibitem{Wi-Flux}
E. Witten,
{\it \color{darkblue}On Flux Quantization In M-Theory And The Effective Action},
J. Geom. Phys. 22:1-13 (1997),
[\href{https://doi.org/10.1016/S0393-0440(96)00042-3}{\tt doi:10.1016}],
[\href{https://arxiv.org/abs/hep-th/9609122v2}{\tt arXiv:9609122v2}].



 \bibitem{GSS24-SuGra}
G. Giotopoulos, H. Sati, and U. Schreiber, {\it \color{darkblue} Super-Flux Quantization on 11d Superspace},
J. High Energy Physics {\bf 2024}  (2024) 82, 
[\href{https://doi.org/10.1007/JHEP07(2024)082}{\tt doi:10.1007}],
[\href{https://arxiv.org/abs/2403.16456}{\tt arXiv:2403.16456}].



\bibitem{FSS2016}
D. Fiorenza, H. Sati, U. Schreiber,
{\it \color{darkblue}Rational sphere valued supercocycles in M-theory and type IIA string theory},
J. Geom. Phys. 114 (2017) 91-108,
 [\href{https://doi.org/10.1016/j.geomphys.2016.11.024}{\tt doi:10.1016}],  
 [\href{https://arxiv.org/abs/1606.03206v3}{\tt arXiv1606.03206v3}].

 



\bibitem{GSS24-FluxOnM5}
G. Giotopoulos, H. Sati, and U.  Schreiber,
{\it \color{darkblue} Flux Quantization on M5-Branes},
J. High Energy Physics {\bf 2024} (2024) 140,
[\href{https://doi.org/10.1007/JHEP10(2024)140}{\tt doi:10.1007}],
[\href{https://arxiv.org/abs/2406.11304}{\tt arXiv:2406.11304}].

\bibitem{FSSString}
D.Fiorenza, H. Sati, and U.  Schreiber,
{\it \color{darkblue}Twisted Cohomotopy implies twisted String structure on M5-branes},
J. Math. Phys. 62, 042301 ( 2021),
[\href{https://doi.org/10.1063/5.0037786}{\tt doi:10.1063}],
[\href{https://arxiv.org/abs/2002.11093v2}{\tt arXiv:2002.11093v2}].


\bibitem{M5Anomaly}
H. Sati, U. Schreiber,
{\it \color{darkblue} Twisted Cohomotopy implies M5-brane anomaly cancellation},
Lett. Math. Phys. 111 Nr. 120 (2021),
[\href{https://doi.org/10.1007/s11005-021-01452-8}{\tt doi:10.1007}],
[\href{https://arxiv.org/abs/2002.07737v2}{\tt arXiv:2002.07737v2}].





\bibitem{FSS21-Hopf}
D. Fiorenza, H. Sati, and U. Schreiber,
{\it \color{darkblue} Twisted Cohomotopy implies M5 WZ term level quantization},
Commun. Math. Phys. {\bf 384} (2021), 403-432,
[\href{https://doi.org/10.1007/s00220-021-03951-0}{\tt doi:10.1007}],
[\href{https://arxiv.org/abs/1906.07417}{\tt arXiv:1906.07417}].

\bibitem{FSS19}
D. Fiorenza, H. Sati, and U. Schreiber,
{\it \color{darkblue} Super-exceptional geometry: origin of heterotic M-theory and super-exceptional embedding construction of M5},
J. High Energ. Phys. 2020, 107 (2020),
[\href{https://doi.org/10.1007/JHEP02%282020%29107}{\tt doi:10.1007}],
[\href{https://arxiv.org/abs/1908.00042v2}{\tt arXiv:1908.0004v2}].

\bibitem{PB1}
P. Banerjee,
{\it \color{darkblue} Gauge potentials on the M5 brane in twisted equivariant cohomotopy},
JHEP 12 (2025) 162,
[\href{https://doi.org/10.1007/JHEP12(2025)162}{\tt https://doi.org/10.1007}],
[\href{https://arxiv.org/abs/2507.07049v2}{\tt arXiv:2507.07049v2}].

\bibitem{PB2}
P. Banerjee,
{\it \color{darkblue} M5 brane to D4 brane via cyclification of rational relative 3-cohomotopy},
JHEP 08 (2026) 015,
[\href{https://doi.org/10.1007/JHEP08(2026)015}{\tt https://doi.org/10.1007}],
[\href{https://arxiv.org/abs/2601.02293v2}{\tt arXiv:2601.02293v2}].

\bibitem{Twistorial}
D. Fiorenza, H. Sati, U. Schreiber,
{\it \color{darkblue}Twistorial Cohomotopy implies Green-Schwarz anomaly cancellation},
Reviews in Mathematical Physics Vol. 34, No. 05 (2022) 2250013,
[\href{https://doi.org/10.1142/S0129055X22500131}{\tt doi:10.1142}],
[\href{https://arxiv.org/abs/2008.08544v3}{\tt arXiv:2008.08544v3}].

\bibitem{rht0}
Y. Felix, S. Halperin, J.-C. Thomas,
{\it \color{darkblue} Rational homotopy theory},
Graduate Texts in Mathematics, vol. 205 Springer (2001),
[\href{doi:10.1007/978-1-4613-01015-9}{\tt doi:10.1007/978-1-4613-0105-9}].



\bibitem{rht1}
K. Hess,
{\it \color{darkblue} Rational homotopy theory: a brief introduction},
[\href{https://arxiv.org/abs/math/0604626v2}{\tt arXiv:0604626v2}].

\bibitem{Polchinski}
J. Polchinski,
{\it \color{darkblue}Monopoles, Duality, and String Theory},
Int. J. Mod. Phys. A19S1:145-156,2004,
[\href{https://doi.org/10.1142/S0217751X0401866X}{\tt doi:10.1142}],
[\href{https://arxiv.org/abs/hep-th/0304042v1}{\tt arXiv:0304042v1}].

\bibitem{BS}
T. Banks, N. Seiberg,
{\it \color{darkblue}Symmetries and Strings in Field Theory and Gravity},
Phys.Rev.D83:084019,2011,
[\href{https://doi.org/10.1103/PhysRevD.83.084019}{\tt doi:83.084019}],
[\href{https://arxiv.org/abs/1011.5120v2}{\tt arXiv:1011.5120v2}].

\bibitem{FSS12}
D. Fiorenza, H. Sati, U. Schreiber,
{\it \color{darkblue}Multiple M5-branes, String 2-connections, and 7d nonabelian Chern-Simons theory},
Adv. Theor. Math. Phys. 18 (2014), 229 - 321,
[\href{https://doi.org/10.4310/ATMP.2014.v18.n2.a1}{\tt doi:10.4310}],
[\href{https://arxiv.org/abs/1201.5277v1}{\tt arXiv:1201.5277v1}].

\bibitem{CS}
C. Saemann, L. Schmidt,
{\it \color{darkblue}The Non-Abelian Self-Dual String and the (2,0)-Theory},
Lett. Math. Phys. 110 (2020) 1001-1042,
[\href{https://doi.org/10.1007/s11005-019-01250-3}{\tt doi:10.1007}],
[\href{https://arxiv.org/abs/1705.02353v3}{\tt arXiv:1705.02353v3}].


\bibitem{sp}
J. P.  May,
{\it \color{darkblue} A note on the splitting principle},
Topology and its Applications, Volume 153, Issue 4,
[\href{https://doi.org/10.1016/j.topol.2005.02.007}{\tt doi:10.1016}].

\bibitem{bt}
A. Borel, 
{\it \color{darkblue} “Sur la cohomologie des espaces fibrés principaux et des espaces homogènes de groupes de Lie compacts”}, 
Annals of Mathematics 57 (1953), 115–207.

\bibitem{HS6d}
H. Sati,
{\it \color{darkblue}Six-dimensional gauge theories and (twisted) generalized cohomology},
J.Geom.Phys. 231 (2027) 106004,
[\href{https://doi.org/10.1016/j.geomphys.2026.106004}{\tt doi:10.1016}],
[\href{https://arxiv.org/abs/1908.08517v1}{\tt arXiv:1908.08517v1}].

\bibitem{Tachikawa}
K. Ohmori, H. Shimizu, Y. Tachikawa, K. Yonekura,
{\it \color{darkblue}Anomaly polynomial of general 6d SCFTs},
PTEP 2014 (2014) 10, 103B07,
[\href{https://doi.org/10.1093/ptep/ptu140}{\tt doi:10.1093}],
[\href{https://arxiv.org/abs/1408.5572v2}{\tt arXiv:1408.5572v2}].

\bibitem{Anyons}
H. Sati, U. Schreiber,
{\it \color{darkblue}Engineering of Anyons on M5-Probes via Flux Quantization},
SciPost Phys. Lect. Notes 107 (2025),
[\href{https://doi.org/10.21468/SciPostPhysLectNotes.107}{\tt doi:10.21468}],
[\href{https://arxiv.org/abs/2501.17927v3}{\tt arXiv:2501.17927v3}].


\end{thebibliography}
\end{document}